\documentclass[reprint,superscriptaddress,amsmath,amssymb,aps,prb]{revtex4-2}

\usepackage{graphicx}
\usepackage{color}
\usepackage{bm}
\usepackage[breaklinks=true,colorlinks,citecolor=blue,linkcolor=blue,urlcolor=blue]{hyperref}

\def\be {\begin{equation}}
\def\ee {\end{equation}}
\def\bea{\begin{eqnarray}}
\def\eea{\end{eqnarray}}
\def\nn{\nonumber}

\begin{document}

\title{Probing Interlayer Spin Orders in 2D Magnets by Nonlinear Transport: A Two-Parameter Building Block Model}

\author{Kamal Das}
\affiliation{Department of Condensed Matter Physics, Weizmann Institute of Science, Rehovot 7610001, Israel}
\affiliation{Department of Physics, The Pennsylvania State University, University Park, Pennsylvania 16802, United States}
\author{Binghai Yan}
\email{binghai.yan@psu.edu}
\affiliation{Department of Condensed Matter Physics, Weizmann Institute of Science, Rehovot 7610001, Israel}
\affiliation{Department of Physics, The Pennsylvania State University, University Park, Pennsylvania 16802, United States}
\affiliation{Center for Theory of Emergent Quantum Matter, The Pennsylvania State University, University Park, Pennsylvania 16802, United States}

\begin{abstract}
The advent of layered magnetic quantum materials has enabled layer-resolved spin orders in thin films, leading to a rich combinatorial landscape of magnetic states, while the detection of complicated spin orders poses challenges for conventional techniques. In this work, we propose that the second-order nonlinear transport can detect spin orders sensitively from its hysteresis loop, related to the quantum metric in the band structure. We demonstrate the spin order detection 
in an emerging layered antiferromagnet (AFM) CrSBr, by calculations. Furthermore, we propose a Lego-stacking model to predict the nonlinear conductivity with only two parameters to reproduce the ab initio accuracy. Our work will be useful in understanding nonlinear transport measurements and revealing the underlying magnetic states in 2D quantum materials.
\end{abstract}

\maketitle

\section{Introduction}
\label{sec:introduction}
2D magnetism provides a powerful platform for low-dimensional spin physics and high-density spintronics application~\cite{burch_N2018_magnetism,wang_ACSN2022_the,ahn_PQE2024_progress}. A key feature of these materials is their weak (strong) interlayer (intralayer) coupling, which allows individual layers to act as nearly independent magnetic units. By flipping spins in these layers, achievable through external stimuli~\cite{huang_N2017_layer,jiang_NM2018_electric,huang_NN2018_electrical, jiang_NN2018_controlling, sun_N2019_giant, song_NM2019_switching,li_NM2019_pressure, cenker_NN2022_reversible,diederich_NN2023_tunable}, an $N$-layer stack can host an exponentially large $2^N$ manifold of magnetic configurations—a tunability absent in bulk magnets. However, resolving such complex spin orders remains challenging for conventional probes like neutron diffraction or magnetic susceptibility.

To address this, techniques such as the magneto-optical circular dichroism, Kerr effect~\cite{gong_N2017_discovery,huang_N2017_layer}, and linear anomalous Hall effect~\cite{deng_S2020_quantum} are widely employed. However, these methods are primarily sensitive to out-of-plane net magnetization, limiting their utility. In particular, they fail in in-plane magnets like CrCl$_3$~\cite{klein_NP2019_enhancement} and CrSBr\cite{telford_AM2020_layered}, and can not distinguish layer configurations with identical net magnetization, e.g., $\uparrow \downarrow \uparrow$ and $\uparrow  \uparrow \downarrow$, where each arrow denotes spin orientation of individual layer. Other techniques, such as the conventional linear magnetoresistance~\cite{ye_ACSN2022_layer}, photoluminescence~\cite{wilson_NM2021_interlayer}, and even the recently proposed tunneling magnetoresistance~\cite{liu_PRB2025_spin} suffer from similar limitations due to their insensitivity to time reversal $({\mathcal T})$ or inversion $({\mathcal P})$ symmetry.  Consequently, while these techniques detect the spin flips via discontinuities in the corresponding responses, they often lack the selectivity to uniquely identify the specific layer spin order. 
Recent phase-resolved second harmonic generation~\cite{sun_NM2025_resolving,hong2025charge} provides a promising detection for the interlayer magnetic orders in CrSBr.  

\begin{figure*}[t]
\centering
\includegraphics[width =  \linewidth]{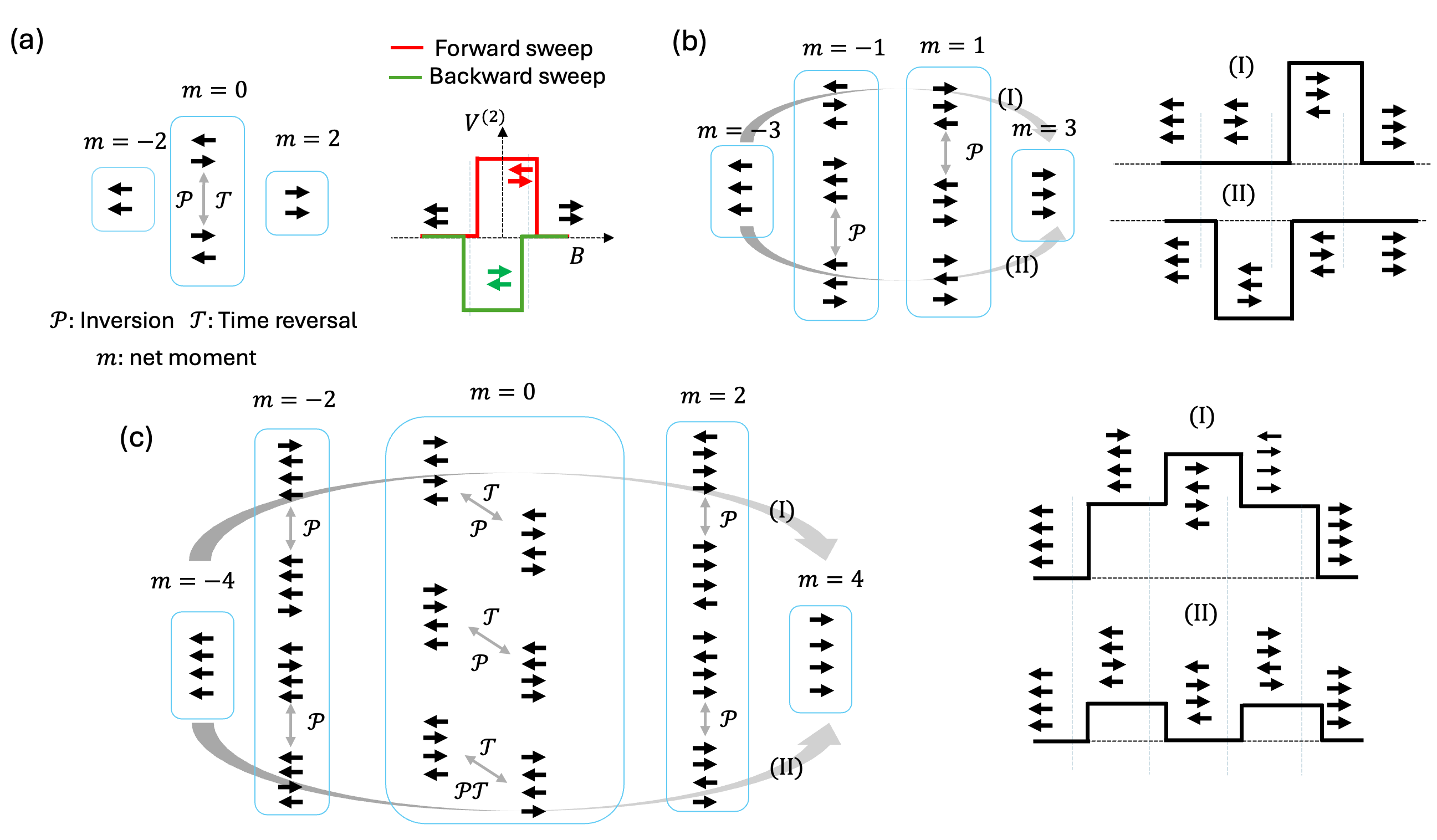}
\caption{\textbf{Layer spin orders and magnetic field sweep loops of nonlinear responses:} (a) Left: The layer spin configurations in bilayer for different net magnetic moments (${\bm m}$) written on the top. The configurations at ${\bm m}=0$ are related by inversrion $({\mathcal P})$ and time reversal $({\mathcal T})$ symmetry. Right: The magnetic field ($B$)-induced hysteresis loop of nonlinear response ($V^{(2)}$). The anti-symmetric nature between the two degenerate states for ${\bm m}=0$ originates from the ${\mathcal P}/{\mathcal T}$ symmetry-related layer spin configurations. (b) Left: The layer spin orders in a three-layer system. One of the states in ${\bm m}=\pm 1$ is inversion symmetric, and the rest two are inversion related. Right: Two possible magnetic field-induced forward paths and the coresponding nonlinear signal. (c) Left: The layer spin configurations in a four-layer system. The symmetry relation between the configurations are highlighted. The ${\mathcal P} {\mathcal T}$ represents the combined parity-time reversal symmetry. Right: Two possible forward paths with the corresponding nonlinear response. 
}
\label{fig_1}
\end{figure*}

In this work, we propose that the second order nonlinear electric transport arising from the quantum metric can sensitively detect the layer magnetic order in 2D quantum materials. 
While nonlinear transport has previously been used to track Néel vector orientation~\cite{wang_N2023_quantum,gao_S2023_quantum,jo_AM2025_anomalous}, we show that its capability extends well beyond detecting global spin reversals. Because nonlinear transport is insensitive to the net magnetization and reverses sign under both the ${\mathcal T}$ and ${\mathcal P}$ operations, it resolves the fine structure of magnetic transitions by directly identifying individual layer spin flips. These layer-resolved reconfigurations appear as distinct plateaus in the conductivity hysteresis loop, with their sign, magnitude, and symmetry uniquely encoding the underlying spin order as illustrated by representative examples in Fig.~\ref{fig_1}.  
We demonstrate these features using first-principles calculations on up to four-layer of CrSBr. However, beyond this thickness, the rapid increase of possible spin configurations makes a configuration-by-configuration first-principles treatment impractical. Addressing this, we introduce a Lego-like building-block model that expresses the nonlinear response of an arbitrary multilayer spin configuration in terms of only two effective parameters. The model retains near-first-principles accuracy while providing an efficient framework for predicting and interpreting nonlinear-transport signals in thicker multilayer magnets.

\section{Layer-spin flip and nonlinear transport in \texorpdfstring{\NoCaseChange{CrSBr}}{CrSBr}}
\label{sec:crsbr}
CrSBr~\cite{dziebel_NL2024_crsbr,goser_JMMM1990_magnetization,telford_AM2020_layered,telford_NM2022_coupling,lopez-paz_NC2022_dynamic,lee_NL2021_magnet,wilson_NM2021_inter,liu_ACSN2022_a,rizzo_AM2022_visual,dirnberger_N2023_magneto,guo_NC2024_extraordinary, vakili_NC2024_doping,bagani_arxiv_2024imaging} provides a particularly suitable platform for demonstrating our proposal for three reasons. First, it is an air-stable semiconductor with a relatively high N\'eel temperature, $T_N \approx 132 $ K, where experiments have observed layer-by-layer spin reversal under an easy-axis magnetic field with a relatively small saturation field~\cite{ye_ACSN2022_layer,sun_NM2025_resolving,liu_PRB2025_spin}. Second, nonlinear transport is symmetry-allowed in CrSBr thin films with the advantage that any component of nonlinear current that remains unchanged under magnetic-order reversal (i.e., time-reversal even) is forbidden. Thus the entire nonlinear signal changes without any constant background providing a clean experimental fingerprint of the spin order. Third, nodal ring near the conduction band edge strongly enhances the nonlinear response~\cite{das_NL2025_surface}, improving its experimental detectibility.

 Above the N\'eel temperature, both even- and odd-layer CrSBr films are inversion symmetric. The inversion center, however, lies within the central layer for odd-layer but in between the two central layer for even-layer. Due to this, when magnetic order develops, the symmetry differs with the number of layers. Lets consider the scenario of the ground state where each ferromagnetic layer is AFM coupled with the adjacent layers (A-type) with spins aligning along the $b (y)$-axis. Because spin do not change under inversion, this operation maps layers with the same spin orientation onto each other in odd-layer films preserving the ${\mathcal P}$ symmetry, which forbids nonlinear response. In even-layer films, by contrast, inversion exchanges layers with oppositely oriented spins and hence thereby breaking the ${\mathcal P}$-symmetry. The combined ${\mathcal P} {\mathcal T}$ symmetry however remains preserved because time reversal simultaneously reverses the spins. Consequently, the broken inversion allows second-order transport while the ${\mathcal P} {\mathcal T}$ symmetry forbids the time reversal even component~\cite{lee_NL2021_magnet,jo_AM2025_anomalous,das_NL2025_surface}.

Crucially, the purely time-reversal-odd character of the nonlinear response survives arbitrary layer-spin flips, despite the resulting ${\mathcal P} {\mathcal T}$-symmetry breaking. The reason is that every spin configuration, for any layer number and any set of flips, preserve two symmetries that act within each individual layer: $\bar {\mathcal M}_y \equiv \{{\mathcal M}_y |(0,\frac{1}{2}, 0)\}$ and $\bar {\mathcal M}_x {\mathcal T} \equiv \{{\mathcal M}_x |(\frac{1}{2},0,0)\}{\mathcal T}$. Together, they constrain the in-plane nonlinear conductivities $\sigma_{i;jl} = J_{i}/E_j E_l$ with $(i,j,l) \in (x,y)$. The $\bar {\mathcal M}_y$ symmetry transforms the current and the electric field as $(J_x, J_y) \to (J_x ,-J_y)$ and $(E_x, E_y) \to (E_x ,-E_y)$, respectively, restricting the allowed responses to $\sigma_{x;xx}$, $\sigma_{x;yy}$ and $\sigma_{y;xy}$. Furthermore, the additional $\bar {\mathcal M}_x {\mathcal T}$ symmetry which transforms $(J_x, J_y) \to (J_x ,-J_y)$, $(E_x, E_y) \to (-E_x ,E_y)$, and scattering time $\tau \to -\tau$, zeroes out all time-reversal-even contributions within these surviving components. See SM for details. The allowed nonlinear conductivities are therefore entirely odd under magnetic-order reversal.

\begin{figure*}[t!]
\centering
\includegraphics[width =  \linewidth]{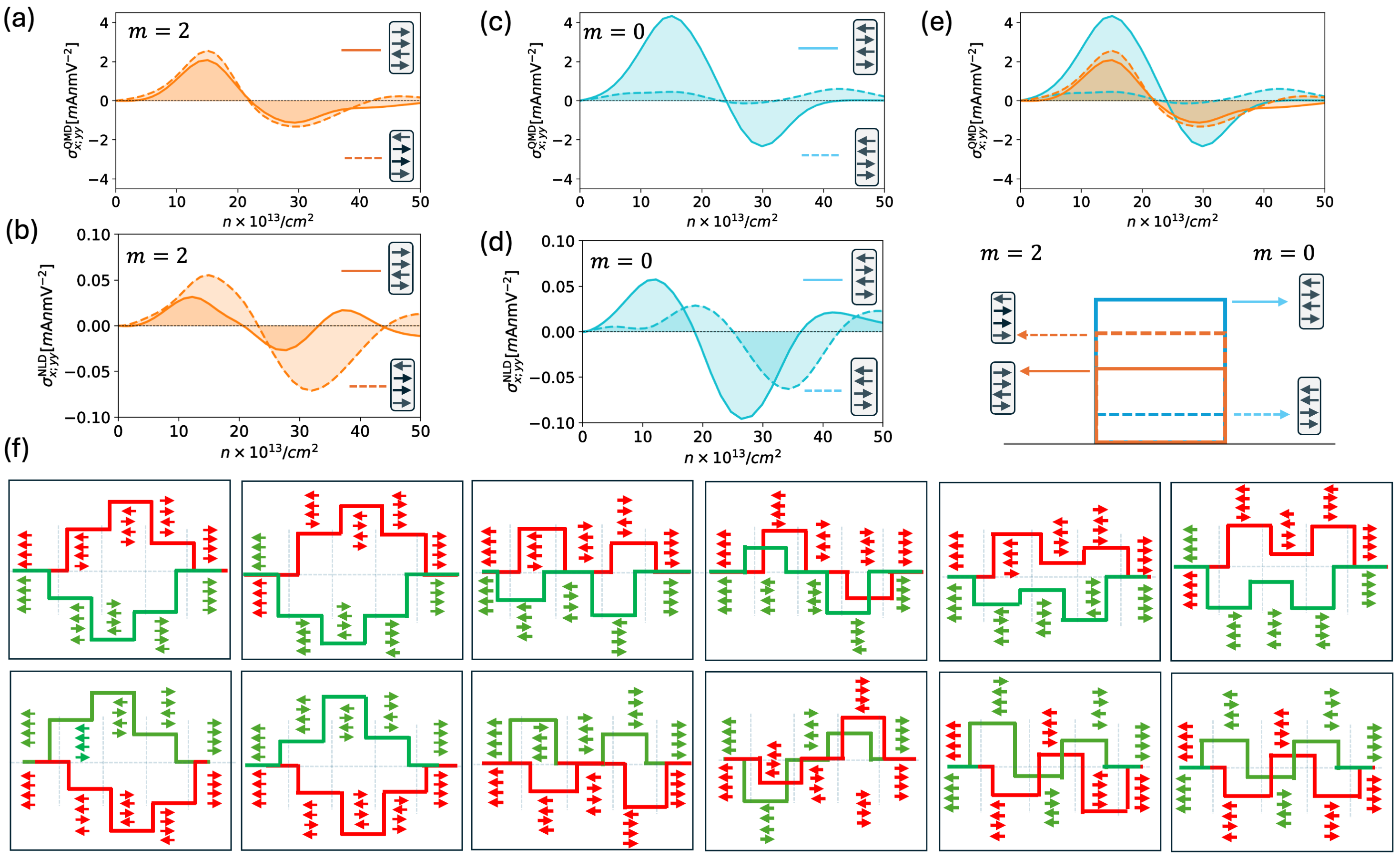}
\caption{\textbf{Possible hysteresis loops of nonlinear response in 4L CrSBr:} (a)-(b) The nonlinear conductivities for the two unique configurations for ${\bm m}=2$ sates. The solid lines are for the $\uparrow\uparrow\downarrow\uparrow$ and the dashed lines are for $\downarrow\uparrow\uparrow\uparrow $. (c)-(d) The nonlinear conductivities for the two unique configurations for ${\bm m}=0$ states. The solid lines are for the $\downarrow\uparrow\downarrow\uparrow$ and the dashed lines are for $\downarrow\downarrow\uparrow\uparrow $.  The top panels are for the quantum metric dipole (QMD), and the bottom panels are for nonlinear Drude (NLD) contribution. (e) Comparison of nonlinear conductivities for all configurations followed by schematic representation of this in the bottom. (f) The twelve possible hysteresis loops.  The red arrow (and box) represents the forward sweep, and the green arrow (and box) represents the backward sweep. For drawing the loops, we used the relative strength convention shown in the bottom panel of (e).
}
\label{fig_2}
\end{figure*}

\section{Theory of nonlinear transport}
\label{sec:basics}
Having established which components of the nonlinear response are finite, we now turn to the microscopic mechanisms underlying these conductivities and how they are inferred from experiments. Within the constant relaxation time approximation, the semiclassical theory predicts two time-reversal odd contributions~\cite{gao_PRL2014_field,das_PRBL2023_intrin,kaplan_PRL2024_uni} given by~\cite{kaplan_PRL2024_uni}
\begin{subequations} 
\begin{align} \label{NLD}
\sigma_{i;jl}^{\rm NLD} &= -\tau^2\dfrac{e^3}{ \hbar^3}\sum_n\int_{\bm k} f_n \partial_i \partial_j \partial_l  \epsilon_{n} ~, 
\\
\sigma_{i;jl}^{\rm QMD}  &= - \dfrac{e^3}{\hbar} \sum_{n} \int_{\bm k} f_n \big[ 2 \partial_i   {\mathcal G}^n_{jl} - \frac{1}{2} \left( \partial_{j}  {\mathcal G}^n_{il} + \partial_{l} {\mathcal G}^n_{ij}\right) \big]. \label{QMD}
\end{align}
\end{subequations}
Here, $\partial_i$ stands for $\partial/\partial {k_i}$, $f_n$ for the Fermi function, $\epsilon_n$ for the energy, and ${\mathcal G}_{ij}^n$ for the band normalized quantum metric given by ${\mathcal G}_{ij}^{n} =\sum_{p\neq n}  2 {\rm Re} [\langle u_n  |\partial_i {\mathcal H}| u_p \rangle \langle u_p  |\partial_j {\mathcal H} | u_n  \rangle]/(\epsilon_n -\epsilon_p)^3$.
Equation~\eqref{NLD} is the nonlinear Drude (NLD) contribution originating from the second-order distortion of the Fermi surface. Equation~\eqref{QMD} is the band normalized quantum metric dipole (QMD) contribution originating from the linear field-induced correction to the Berry curvature~\cite{gao_PRL2014_field} and quadratic field-induced correction to the quasi-particle energy~\cite{kaplan_PRL2024_uni}.

Beyond the intrinsic NLD and QMD contributions, extrinsic mechanisms like the side-jump and skew scattering~\cite{atencia_PRBL2023_disorder,gong_arxiv2025_nonlinear} may also contribute to the time reversal odd nonlinear response. While these contributions may modify the strength of the signal, we restrict our analysis to the intrinsic contributions which are sufficient to establish the symmetry based connection between nonlinear transport and layer spin order.

In experiments, the nonlinear response is probed by measuring hysteresis loops in forward and backward magnetic field sweeps, as illustrated for bilayer in Fig.~\ref{fig_1}(a). If the spins flip one layer at a time, an $N$-layer film has $N$ choices for the first flip, $N-1$ for the second, and so on, giving $N!$ possible spin-flip paths. Time-reversal-related paths form pairs, leaving $N!/2$ distinct hysteresis loops (see SM for details). Although these paths pass through the same magnetization sectors, they contain different intermediate spin configurations as shown in Fig.~\ref{fig_1}(b)-(c). In such configurations, the time-reversal odd nonlinear response vanishes when $\mathcal P$-symmetry is present, changes sign between configurations related by either $\mathcal P$ or $\mathcal T$ symmetry, and remains unchanged between ${\mathcal P}{\mathcal T}$-related configurations. Consequently, the sequence of zero, positive, and negative plateaus in the nonlinear hysteresis loop provides a unique fingerprint of the underlying spin order.  We demonstrate this correspondence below for four-layer CrSBr.

\section{Four-layer \texorpdfstring{\NoCaseChange{CrSBr}}{CrSBr}}
\label{sec:four_layer}
During a magnetic-field sweep, sequential layer-spin flip drives a four-layer film through four transitions among the five magnetization sectors ${\bm m}=-4,-2,0,2,$ and $4$ as shown in Fig.~\ref{fig_1}(c). Applying the $N!/2 =12$ counting discussed above gives 12 distinct hysteresis loops whose shape are decided by sign and strngth of underlying $2^4=16$ layer-spin configurations.

The fully polarized configurations with ${\bm m}=\pm4$ are inversion symmetric and therefore exhibit no nonlinear response. The ${\bm m}=2$ sector contains four configurations organized into two distinct inversion-related pairs: $\{\uparrow\downarrow\uparrow\uparrow,\uparrow\uparrow\downarrow\uparrow\}$ and $\{\uparrow\uparrow\uparrow\downarrow,\downarrow\uparrow\uparrow\uparrow\}$. Here and afterwards, we use the symbol $\uparrow (\downarrow)$ to denote rightward (leftward) spins along the $b$-axis. In each spin sequence, layers are ordered from the top surface on the left to the bottom surface on the right. The configurations in the first pair contain two AFM interlayer coupling, whereas those in the second contain one. The four ${\bm m}=-2$ configurations are time-reversed partners of ${\bm m}=2$ and consequently produce nonlinear responses of equal magnitude and opposite sign (see SM). The ${\bm m}=0$ sector contains six configurations. Four form two inversion-related pairs: $\{\uparrow\downarrow\uparrow\downarrow,\downarrow\uparrow\downarrow\uparrow\}$ and $\{\uparrow\uparrow\downarrow\downarrow,\downarrow\downarrow\uparrow\uparrow\}$, containing three and one AFM interlayer coupling, respectively. The remaining configurations, $\uparrow\downarrow\downarrow\uparrow$ and $\downarrow\uparrow\uparrow\downarrow$, are individually inversion symmetric and hence have zero nonlinear response. Thus, symmetry reduces the 16 possible configurations to four independent nonzero response values—two in the \({\bm m}=2\) sector and two in the \({\bm m}=0\) sector—while all remaining responses either vanish or are fixed by symmetry.

To uniquely correlate the plateau heights of the nonlinear response hystersis loops at a certain magnetization to a particular layer spin order requires knowing the relative strength of nonlinear response of the symmetry-unrelated degenerate configurations. For that we perform first principle calculation of the nonlinear response of two configurations of ${\bm m}=2$ and ${\bm m}=0$ which presented in Fig.~\ref{fig_2}(a)-(b) and Fig.~\ref{fig_2}(c)-(d), respectively, as a function of carrier density. The top panels show the QMD contributions and bottom panels show the NLD contributions. We have presented the transverse $\sigma_{x;yy}$ component here while the rest are shown in the SM. The nonlinear conductivities generally satisfy $\sigma^{\uparrow\uparrow\downarrow\uparrow} < \sigma^{\downarrow\uparrow\uparrow\uparrow } $ for the ${\bm m}=2$ and $\sigma^{ \downarrow\uparrow\downarrow\uparrow} > \sigma^{ \downarrow\downarrow\uparrow\uparrow}$ for the ${\bm m}=0$ configurations. Notably the nonlinear QMD conductivity dominates~\cite{das_NL2025_surface} and a comparison between all the configurations with non-zero response is shown in Fig.~\ref{fig_2}(e).

These findings can be rationalized by considering two key factors that determine the strength of the nonlinear signal: (a) the number of interlayer AFM couplings and (b) the surface effect. Because AFM coupling locally breaks inversion symmetry, the nonlinear response is expected to increase with the number of AFM coupling. On the other hand, surface layers contribute dominantly due to surface inversion symmetry breaking~\cite{das_NL2025_surface}. Taken together, this suggests a surface whose outermost layer is AFM-coupled to the adjacent inner layer contributes more strongly to the nonlinear response than one with FM interlayer coupling. For ${\bm m}=2$, the number of AFM couplings suggest $\sigma^{\uparrow\uparrow\downarrow\uparrow } > \sigma^{\downarrow\uparrow\uparrow\uparrow } $. The surface layer contribution, however, suggest the opposite. In $ \uparrow\uparrow\downarrow\uparrow $, the identical surface spins at the inversion related surfaces leads to opposite contribution. Contrary to this, the surface spin in $\downarrow\uparrow\uparrow\uparrow $ are opposite and related by ${\mathcal P}{\mathcal T}$ symmetry, leading to an additive contributions. As a result, we expect $\sigma^{\uparrow\uparrow\downarrow\uparrow} < \sigma^{\downarrow\uparrow\uparrow\uparrow } $. The calculated ordering $\sigma^{\uparrow\uparrow\downarrow\uparrow} < \sigma^{\downarrow\uparrow\uparrow\uparrow } $ therefore suggests that the surface contribution outweighs the trend expected from the number of AFM couplings. For ${\bm m}=0$, by contrast, the two effects reinforce each other. The $\downarrow\uparrow\downarrow\uparrow$ configuration contains three AFM interlayer couplings, including two AFM-coupled surfaces, whereas $\downarrow\downarrow\uparrow\uparrow$ contains only one AFM coupling and has two FM-coupled surfaces. Both considerations therefore predict $\sigma^{\downarrow\uparrow\downarrow\uparrow} > \sigma^{\downarrow\downarrow\uparrow\uparrow}$, in agreement with the first-principles results.

Combining the symmetry relations with the calculated relative strengths of nonlinear responses of the four independent configurations, we construct the 12 nonlinear hysteresis loops shown in Fig.~\ref{fig_2}(f), using the hierarchy summarized in the lower panel of Fig.~\ref{fig_2}(e). Along each spin-flip path, a plateau either vanishes for an inversion-symmetric configuration or takes the value associated with one of the four symmetry-inequivalent noncentrosymmetric configurations: $\sigma^{\uparrow\uparrow\downarrow\uparrow}$, $\sigma^{\downarrow\uparrow\uparrow\uparrow}$, $\sigma^{\downarrow\uparrow\downarrow\uparrow}$, and $\sigma^{\downarrow\downarrow\uparrow\uparrow}$, together with the values of their symmetry partners. The resulting sequence of plateau heights thus distinguishes the different spin-flip paths.

\begin{figure*}[t]
\centering
\includegraphics[width = \linewidth]{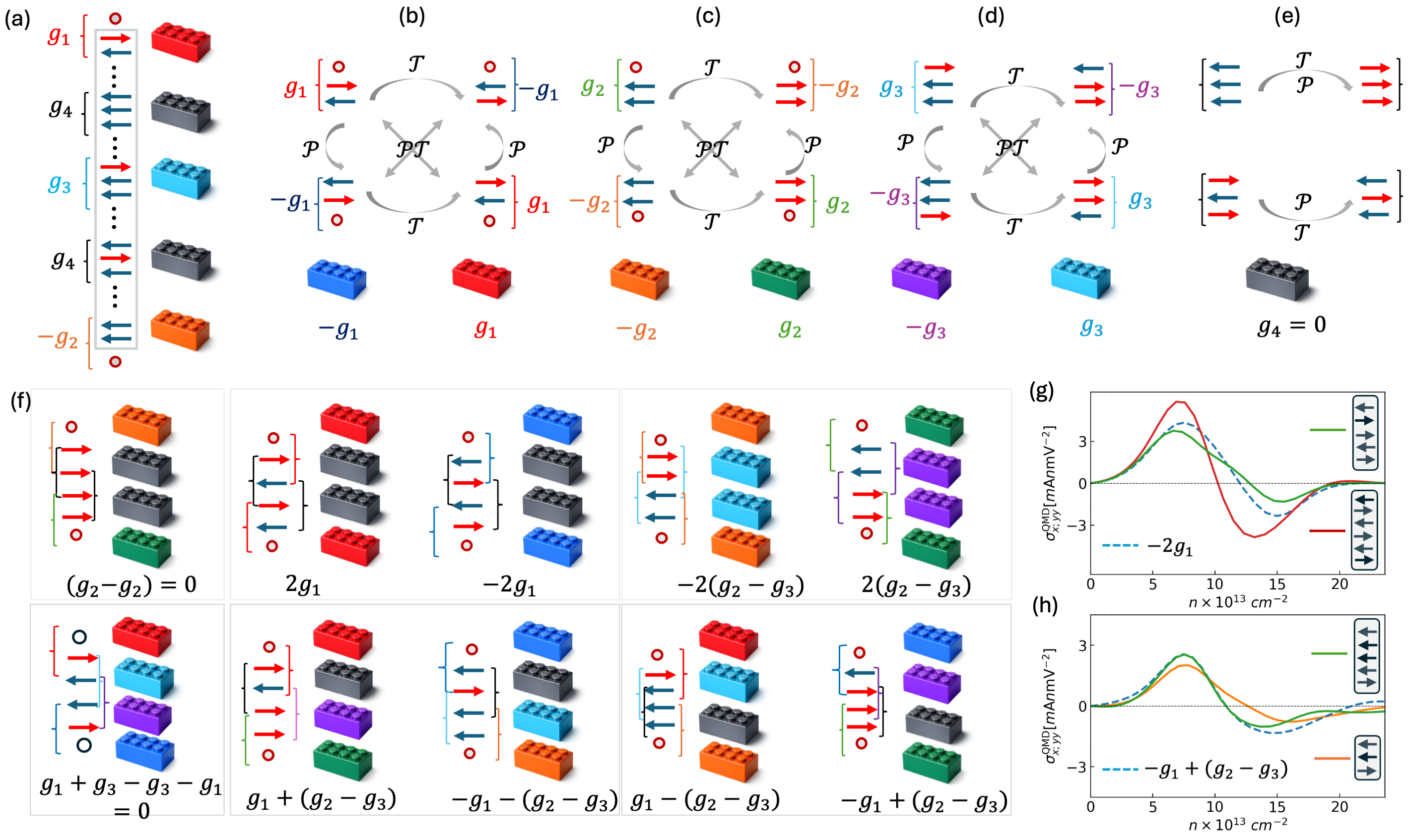}
\caption{\textbf{Lego-bricks for nonlinear transport in multilayer magnets:} (a) The five inequivalent local building blocks with nearest neighbor coupling in an arbitrary spin multi-layer system. Trivial zero parameters are shown by black Lego bricks and denoted by $g_4$. The red represents AFM surface coupling, the orange represents FM surface coupling, and the cyan represents building blocks from bulk layers. The symmetry-related configurations of these components are highlighted in (b)-(e). (f) The decomposition of the nonlinear conductivities in terms of the Lego brick for the four layer system. The predictive power of the model is illustrated in (g)-(h). Results from the ab-initio calculation for CrSBr 6L and 5L are shown for comparison with the model predictions in (g). In panel (h) the comparison with the 3L and 5L are shown.
}
\label{fig_3}
\end{figure*}

\section{Lego-like model of nonlinear transport for multilayer systems}
\label{sec:lego}
The four-layer analysis provides a proof of principle for identifying layer-spin order from the hysteresis of nonlinear responses. To extend this approach efficiently to thicker multilayers, we now develop a Lego-like building-block model that assembles the total nonlinear response from a common set of local layer contributions.


The physical basis of the model comes from the trends identified in the four-layer analysis: the nonlinear response is determined primarily by the local interlayer spin arrangement and surface termination. We therefore assume that the contribution of each layer depends only on its nearest-neighbor environment, with vacuum included as part of the environment for a surface layer. Within this approximation, arbitrary multilayer spin configuration of any thickness can be decomposed into five inequivalent local building blocks and their symmetry related counterparts as shown in Fig.~\ref{fig_3}(a)-(e). The two surface building blocks are $\circ \uparrow \downarrow $ and $ \downarrow \downarrow \circ  $, where $\circ$ denotes vacuum, corresponding to the AFM and FM coupled surfaces, respectively. The three interior building blocks are $\uparrow \downarrow \downarrow $, $\uparrow \downarrow \uparrow $ and $\uparrow \uparrow \uparrow $. The latter two are inversion symmetric and therefore give zero contribution to the nonlinear response: $\sigma^{ \uparrow \downarrow \uparrow } = \sigma^{\uparrow \uparrow \uparrow} \equiv g_4 =0$, shown as black brick. For the remaining three inversion broken blocks, we define $\sigma^{\circ \uparrow \downarrow} \equiv g_1 $, $\sigma^{\downarrow \downarrow \circ } \equiv - g_2 $, and $\sigma^{ \uparrow  \downarrow \downarrow } \equiv g_3 $ and they are represented by red, orange and cyan Lego bricks, while their negative counterparts are shown in blue, green, and purple.

Before generalizing the model to thicker multilayers, we first examine how these Lego bricks combine in a four-layer system. We begin with the inversion symmetric configurations $\uparrow \uparrow \uparrow \uparrow$ and $\uparrow \downarrow \downarrow \uparrow$ to check whether the Lego models yields zero response consistent with the symmetry. Adding up the layer contributions, we get
\bea \nn
\sigma^{\uparrow\uparrow\uparrow\uparrow} &=& \sigma^{\circ \uparrow\uparrow} + \sigma^{\uparrow\uparrow\uparrow}+ \sigma^{\uparrow\uparrow\uparrow} + \sigma^{\uparrow\uparrow  \circ } = -g_2 +2g_4 +g_2
=0,\\ \nn
\sigma^{\uparrow\downarrow\downarrow\uparrow} &=& \sigma^{\circ \uparrow\downarrow} + \sigma^{\uparrow\downarrow\downarrow}+ \sigma^{\downarrow\downarrow\uparrow} + \sigma^{\downarrow\uparrow  \circ } = g_1 +g_3 -g_3 -g_1
=0.
\eea
For the fully polarized configuration, the two interior layers do not contribute anything ($g_4=0$), while the surface layers cancel each other. For $\uparrow\downarrow\downarrow\uparrow$, the interior layers contribute as well, but cancel in pairs, just as the surface layers do. In both cases, the assembled response from the model vanishes, as required by inversion symmetry.

We now consider the configurations with non-zero responses. For the A-type AFM configuration $\uparrow\downarrow\uparrow\downarrow$ and the double-layer AFM configuration $\uparrow\uparrow\downarrow\downarrow$, adding up the layer contributions gives
\bea
\sigma^{\uparrow\downarrow\uparrow\downarrow}  &=& \sigma^{\circ \uparrow\downarrow}+ \sigma^{\uparrow\downarrow\uparrow} + \sigma^{\downarrow\uparrow\downarrow} + \sigma^{\uparrow\downarrow  \circ} 
=2g_1.
\\
\sigma^{\uparrow\uparrow\downarrow\downarrow} &=& \sigma^{\circ \uparrow\uparrow} + \sigma^{\uparrow\uparrow\downarrow} + \sigma^{\uparrow\downarrow\downarrow} + \sigma^{\downarrow\downarrow \circ} 
=-2(g_2-g_3).
\eea
The A-type AFM response comes entirely from the surface bricks, while the double-layer AFM configuration brings the interior bricks into play as well. Applying the same decomposition, for $\uparrow\downarrow\uparrow\uparrow$ and $\uparrow\uparrow\uparrow\downarrow$ configurations, we obtain 
\be
\sigma^{\uparrow\downarrow\uparrow\uparrow}
=g_1+(g_2-g_3)~,~~ \sigma^{\uparrow\uparrow\uparrow\downarrow}
=g_1-(g_2-g_3).
\ee
These decompositions and their symmetry-related configurations are illustrated in Fig.~\ref{fig_3}(f). Thus, within the model, the response of any four-layer spin configuration reduces to zero or one of the four pair of responses $\pm2g_1$, $\pm2(g_2-g_3)$, $\pm[g_1+(g_2-g_3)]$, and $\pm[g_1-(g_2-g_3)]$. It is to be notated that $g_2$ and $g_3$ appear only through the combination $g_2-g_3$ which effectively reduces the number of independent Lego-brick parameters. 


For an arbitrary \(N\)-layer film, the total nonlinear response is assembled from two surface contributions and \(N-2\) interior contributions. Let $s_i=\pm1$ denote the spin of layer $i$, and label the interlayer bonds by $j=1,\ldots,N-1$. We define
$P_j=1$ for an AFM bond and $P_j=0$ for an FM bond, or equivalently
$P_j=(1-s_js_{j+1})/2$. Within the Lego-brick model, the contribution of an interior layer
$i$ ($2\leq i\leq N-1$) is
\be
c_i=g_3s_i(P_i-P_{i-1})
=\frac{g_3}{2}(s_{i-1}-s_{i+1})~.
\label{eq:ci}
\ee
The first equality expresses the response in terms of the adjacent bond types, while the second expresses it directly in terms of the neighboring spins. Summing over all interior layers gives
\be
\sum_{i=2}^{N-1}c_i
=\frac{g_3}{2}(s_1+s_2-s_{N-1}-s_N)~.
\label{eq:interiorsum}
\ee
Thus, all interior contributions cancel except for terms associated with the two boundaries. In top surface, an AFM termination has $s_2=-s_1$, so its boundary term in
Eq.~\eqref{eq:interiorsum} vanishes and the surface contributes $s_1g_1$. For an FM termination,
$s_2=s_1$, so the surviving interior contribution is $s_1g_3$. Combining it with the surface brick
$-s_1g_2$ gives $-s_1(g_2-g_3)$. The same argument at the bottom surface gives $-s_Ng_1$ for an AFM termination and
$s_N(g_2-g_3)$ for an FM termination. Combining the surface and interior contributions, the total nonlinear response is
\bea \nn
\sigma_N &=& \frac{g_1}{2}\left(s_1-s_2+s_{N-1}-s_N\right)
\\ 
&-&\frac{g_2-g_3}{2}\left(s_1+s_2-s_{N-1}-s_N\right).
\label{eq:total_response}
\eea
Notably, $g_2$ never appears independently. Every FM surface
brick is accompanied by a $g_3$ contribution with the opposite sign. Provided we know the surface and adjacent spin configurations, we can determine the total nonlinear response using Eq.~\eqref{eq:total_response}. The Lego model thus organizes multilayer spin configurations into groups sharing at most nine response values, determined by only two effective parameters. 

To make the model quantitatively predictive, we determine the two effective parameters from first-principles calculations for the four-layer A-type AFM configuration $\downarrow\uparrow\downarrow\uparrow$ and the double-layer AFM configuration $\downarrow\downarrow\uparrow\uparrow$. At each carrier density, the parameters follow from $g_1=-\sigma^{\downarrow\uparrow\downarrow\uparrow}/2$ and $g_2-g_3=\sigma^{\downarrow\downarrow\uparrow\uparrow}/2$. This extraction is performed separately for each conductivity component and for the QMD and NLD contributions. The resulting carrier-density dependence is shown in the SM. The parameters obtained from these two reference configurations are then used to predict the responses of other spin configurations and thicker multilayers.

We test the predictive power of the Lego model. First, we consider the A-type AFM configuration $\downarrow\uparrow\downarrow\uparrow\downarrow\uparrow$ for six layer and $\downarrow\uparrow\uparrow\downarrow\uparrow$ for five layers, for which the Lego brick model decomposition predicts the nonlinear response $-2g_1$. We have compared the result obtain from the Lego parameters (dashed lines) and exact DFT calculation in Fig.~\ref{fig_3}(g). Second, we consider the 3L $\downarrow\downarrow\uparrow$ configuration and the 5L $\downarrow\downarrow\downarrow\downarrow\uparrow$ configuration for which the Lego brick model predicts $-g_1+(g_2-g_3)$. The result obtain from the Lego parameters (dashed lines) and exact DFT calculation in Fig.~\ref{fig_3}(h). The close overlap between the curves validates the robustness of this minimal Lego-brick model. Comparisons for additional configurations are provided in the SM.

\section{Conclusion}
\label{sec:conclusion}
In conclusion, we have shown that nonlinear electrical transport offers a way to distinguish layer-spin configurations that share the same net magnetization, providing information beyond conventional magnetization-sensitive probes. First-principles results for CrSBr demonstrate this sensitivity, while the two-parameter Lego model provides a practical approximation for predicting responses in thicker films. A direct experimental test would be to measure nonlinear-voltage plateaus during layer-by-layer magnetic switching and compare the extracted nonlinear conductivities with the predicted signs and relative magnitudes. Although demonstrated here for CrSBr, this approach could be extended to other layered magnets.

\begin{acknowledgments}
We thank Adam W. Tsen and Yufei Zhao for insightful discussions. B.Y. acknowledges the National Science Foundation through the Penn State Materials Research Science and Engineering Center (MRSEC) DMR 2011839 and the Israel Science Foundation (ISF No. 2974/23).
\end{acknowledgments}

\bibliography{main.bib}

\end{document}